\documentclass[aps,11pt,prx,longbibliography,nofootinbib,superscriptaddress]{revtex4-2}

\usepackage{config}

\begin{document}

\title{Speed limits for coherent quantum learning}

\author{Adam Wesołowski}
\affiliation{Centre for Quantum Technologies, National 
University of Singapore, Singapore}
\affiliation{Department of Computer Science, Royal Holloway University of London}

\author{Jens Eisert}
\affiliation{Dahlem Center for Complex Quantum Systems, Freie Universit\"at Berlin, 14195 Berlin, Germany}

\author{Lirandë Pira}
\email{lpira@nus.edu.sg}
\affiliation{Centre for Quantum Technologies, National University of Singapore, Singapore}

\date{\today}

\begin{abstract}
Coherent quantum learning trains a parameterized quantum model by letting a register of parameters evolve under a Hamiltonian whose potential encodes the loss. We ask how fast such a register can learn. The answer is governed by the loss action, the time integral of the strength of the loss potential, which counts coherent model evaluations and is invariant under any reparametrization of time. We prove that a barren plateau pins the register to its free evolution until the loss action reaches the inverse standard deviation of the loss, so coherent training inherits the exponential cost of hybrid training. On unrestricted black-box landscapes the gain over a classical optimization loop is at most quadratic, and coherent phase learning obeys the Heisenberg limit. We also derive speed limits for the process of learning. Locating a low-loss region that carries $k$ bits of information about an unstructured landscape requires a loss action exponential in $k/2$. Any larger advantage must therefore come from structure in the landscape. For a constant change in output probability and at fixed confidence, the inverse-standard-deviation action bound is the square root of the minimax shot complexity for resolving a Bernoulli loss at the same scale, making the coherent--sampling tradeoff explicit.
\end{abstract}

\maketitle

\section{Introduction}

For several years, variational quantum circuits were widely regarded as one of the most promising routes towards useful computation on near-term quantum devices~\cite{cerezo2021variational,larocca2025review}. In retrospect, some of the associated expectations were presumably overstated: a growing dequantization programme has shown that important families of variational quantum learning models admit efficient classical surrogates, random-feature descriptions, or tensor-network simulations~\cite{schreiber2023classical,sweke2025rff,bermejo2026qcnn}. Noise can strengthen this conclusion by rendering typical circuits effectively shallow even in settings in which it removes conventional barren plateaus~\cite{mele2026noise}. These results provide an essential correction to early optimism. At the same time, the pendulum now risks swinging too far towards blanket pessimism, a concern also raised in recent perspectives on the interpretation of quantum no-go results~\cite{eisert2025mind,zimboras2025myths}. Dequantization results apply under identifiable assumptions on the circuit, data, observable, or noise, and trainability and non-dequantizability are not mutually exclusive in principle~\cite{gilfuster2025trainability}. The relevant question is therefore not whether variational quantum learning is generically advantageous, but which architectures, access models, and training mechanisms can escape the known classical reductions.

Parameterized quantum learning models are commonly trained through a hybrid quantum--classical loop. A quantum device evaluates a loss or its gradient at a chosen parameter setting, and a classical optimizer
uses this information to update the parameters~\cite{larocca2025review}. Beyond dequantization, this training loop presents a separate bottleneck. Losses and their derivatives are expectation values and must normally be inferred from finite measurement data. Resolving a quantity to additive precision $\epsilon$ from independent shots has the familiar $\epsilon^{-2}$ sample cost, and estimating many gradient components can multiply this burden; coherent quantum gradient procedures can improve the precision and dimension dependence in appropriate oracle models, but also make explicit which form of coherent access is required~\cite{gilyen2019gradient}. In a concentration regime the relevant derivatives or loss differences can be exponentially small, turning gradient resolution into an exponential shot cost~\cite{mcclean2018barren,arrasmith2021gradientfree}. \emph{Coherent quantum learning}  (CQL)~\cite{acedo2026cql} offers a different approach. The trainable parameters are discretized and stored in a quantum register, which evolves under a Hamiltonian inspired by quantum Hamiltonian descent~\cite{leng2023qhd}. A kinetic term drives the evolution across parameter space, while a potential term encodes the loss of the model on training data. The resulting interference can concentrate amplitude near low-loss parameters without intermediate measurements, gradient estimation, or classical feedback. A related approach has been proposed independently in Ref.~\cite{burato2026qhd}.

CQL is part of a broader programme in which optimization is implemented by coherent dynamics rather than by a measured outer loop. Quantum Hamiltonian descent and frictional dynamical simulation encode optimization into real-time flow~\cite{leng2023qhd,catli2026dynamical}, while double-bracket quantum algorithms turn Brockett flows and quantum imaginary-time evolution into coherent circuit constructions with monotonic cooling guarantees~\cite{gluza2026doublebracket}. CQL differs in that the evolving coordinates are trainable parameters and the potential is generated by evaluating a model on data, but it shares the programmatic idea that a physically motivated flow can itself be the learning algorithm. The present work asks what this change of training mechanism achieves, and which information-theoretic costs it cannot remove. CQL further changes how a learning algorithm accesses its parameters and objective. Model evaluations act coherently across a superposition of parameter settings, and information about the loss is encoded in the evolution of the register. Such coherent access underlies quantum speedups in search and amplitude estimation, while Hamiltonian dynamics can exploit features of a landscape that are inaccessible to local descent. This distinction separates limitations associated with
a particular training mechanism from those inherent to
the learning problem. This method raises many questions, including: \emph{to what extent can coherent parameter evolution overcome the limitations of hybrid training, and what resources determine its computational advantage?}


\begin{figure}[t]
\centering
\resizebox{0.98\linewidth}{!}{%
\begin{tikzpicture}[
    x=1cm,y=1cm, >=Latex,
    line cap=round, line join=round,
    every node/.style={align=center},
    outline/.style={draw=cqlink, line width=0.75pt, rounded corners=2.3mm, fill=white},
    arrow/.style={-{Latex[length=2mm]}, line width=0.9pt, draw=cqlink},
    smallarrow/.style={-{Latex[length=1.7mm]}, line width=0.7pt, draw=cqlink},
    titletext/.style={font=\bfseries\footnotesize, text=cqlink},
    eqtext/.style={font=\footnotesize},
    subtext/.style={font=\scriptsize, text=black!75}
  ]

\draw[outline] (0.15,5.32) rectangle (3.17,8.48);
\draw[outline] (3.72,5.32) rectangle (12.38,8.48);
\draw[outline] (12.93,5.32) rectangle (15.95,8.48);

\node[font=\bfseries\scriptsize,text=cqlink] at (1.66,8.12) {Parameter register};
\node[eqtext] at (1.66,7.49) {$\ket{\psi_0}$};
\node[subtext] at (1.66,7.13) {e.g.\ uniform state vector $\ket{u}$};
\draw[draw=cqlink!65, thin, ->] (0.52,5.89) -- (2.80,5.89);
\foreach \i in {0,...,7} {
  \fill[cqlmark!32] (0.66+0.25*\i,5.91) rectangle (0.82+0.25*\i,6.48);
  \draw[cqlink!70, thin] (0.66+0.25*\i,5.91) rectangle (0.82+0.25*\i,6.48);
}
\node[subtext] at (1.66,5.60) {$q_0(\theta)=1/N$};

\node[titletext] at (8.05,8.12) {Coherent parameter evolution};
\node[eqtext] at (8.05,7.55) {$i\partial_t\ket{\psi(t)}=[H_0(t)+b(t)H_L]\ket{\psi(t)}$};
\draw[draw=cqlmark!75, fill=cqldriver, rounded corners=1mm]
    (4.67,6.67) rectangle (11.43,7.10);
\node[font=\footnotesize] at (8.05,6.88)
    {Landscape-independent driver $H_0(t)$};
\draw[draw=cqlwarm!85, fill=cqlloss, rounded corners=1mm]
    (4.67,6.04) rectangle (11.43,6.47);
\node[font=\footnotesize] at (8.05,6.25)
    {Loss potential $b(t)H_L$};
\node[eqtext] at (8.05,5.61)
    {Loss action: $\Lambda=\int_0^T b(t)\,dt$};

\node[titletext] at (14.44,8.12) {Measured output};
\node[eqtext] at (14.44,7.45) {$\ket{\psi(T)}$};
\node[subtext] at (14.44,7.10) {measurement $\rightarrow\hat\theta$};
\draw[draw=cqlink!65, thin, ->] (13.30,5.89) -- (15.58,5.89);
\foreach \i/\h in {0/.10,1/.17,2/.12,3/.33,4/.96,5/.41,6/.15,7/.09} {
 \fill[cqlmark!62] (13.44+0.25*\i,5.91) rectangle (13.60+0.25*\i,5.91+\h);
 \draw[cqlmark!85, thin] (13.44+0.25*\i,5.91) rectangle (13.60+0.25*\i,5.91+\h);
}
\node[subtext] at (14.44,5.60) {$q_T(\theta)=|\langle\theta|\psi(T)\rangle|^2$};

\draw[arrow] (3.18,6.72) -- (3.68,6.72);
\draw[arrow] (12.40,6.72) -- (12.91,6.72);

\draw[draw=cqlink!70, line width=0.75pt]
  (8.05,5.31) -- (8.05,4.89)
  (2.66,4.89) -- (13.45,4.89);
\draw[smallarrow] (2.66,4.89) -- (2.66,4.62);
\draw[smallarrow] (8.05,4.89) -- (8.05,4.62);
\draw[smallarrow] (13.45,4.89) -- (13.45,4.62);

\draw[outline] (0.15,0.12) rectangle (5.17,4.53);
\draw[outline] (5.54,0.12) rectangle (10.56,4.53);
\draw[outline] (10.93,0.12) rectangle (15.95,4.53);

\node[titletext] at (2.66,4.16) {Loss concentration};
\node[subtext] at (2.66,3.82) {barren plateaus, coherent batches};
\draw[draw=cqlink!70, thin, ->] (0.80,2.50) -- (4.58,2.50) node[right=-1pt,subtext] {$\theta$};
\draw[draw=cqlink!70, thin, ->] (0.80,2.50) -- (0.80,3.58) node[left=-1pt,subtext] {$L$};
\draw[draw=cqlwarm, line width=1.15pt]
  (0.90,3.26) -- (2.38,3.26)
  .. controls (2.47,3.26) and (2.47,2.68) .. (2.54,2.68)
  .. controls (2.61,2.68) and (2.61,3.26) .. (2.70,3.26)
  -- (4.40,3.26);
\node[subtext] at (3.72,3.47) {small spread $\sigma_{\Gr}$};
\node[subtext] at (2.66,2.12) {raising $\Pr[\hat\theta\in S]$ by $\delta$ requires};
\node[eqtext] at (2.66,1.72) {$\Lambda\ge\delta/\sigma_{\Gr}$};
\node[subtext] at (2.66,0.80)
  {Uniform start, uniform-preserving driver:\\
   small loss spread constrains the\\ deviation from free evolution.};


\node[titletext] at (8.05,4.16) {Query complexity};
\node[subtext] at (8.05,3.82) {unstructured landscapes};
\foreach \row in {0,...,3} {
  \foreach \column in {0,...,7} {
    \draw[draw=cqlink!60,fill=cqlgray] (6.58+0.42*\column,3.53-0.25*\row)
       circle[radius=0.085];
  }
}
\filldraw[draw=cqlink!70,fill=cqlmark] (7.42,3.28) circle[radius=0.085];
\filldraw[draw=cqlink!70,fill=cqlmark] (9.10,2.78) circle[radius=0.085];
\node[subtext] at (8.05,2.44) {$s$ of $N$ marked, $I=\log_2(N/s)$ bits};
\node[subtext] at (8.05,2.12) {reaching $\hat\theta\in S$ requires};
\node[eqtext] at (8.05,1.72) {$\Lambda=\Omega(2^{I/2})$};
\node[subtext] at (8.05,0.80)
  {Any initial state, driver and schedule:\\
   at most quadratic gain over\\ classical sampling.};

\node[titletext] at (13.44,4.16) {Physical constraints};
\node[subtext] at (13.44,3.82) {strength and coupling limits};

\fill[cqlloss]
  (11.85,2.72) -- (11.85,2.86)
  .. controls (12.35,2.88) and (12.45,3.32) .. (12.90,3.32)
  .. controls (13.10,3.32) and (13.20,3.24) .. (13.32,3.20)
  -- (13.32,2.72) -- cycle;
\draw[draw=cqlwarm, line width=0.9pt]
  (11.85,2.86)
  .. controls (12.35,2.88) and (12.45,3.32) .. (12.90,3.32)
  .. controls (13.10,3.32) and (13.20,3.24) .. (13.32,3.20);
\draw[draw=cqlwarm!85, thin] (13.32,2.72) -- (13.32,3.20);
\draw[draw=cqlink!70, thin, densely dashed] (11.85,3.46) -- (13.50,3.46);
\draw[draw=cqlink!70, thin, ->] (11.85,2.72) -- (13.66,2.72);
\draw[draw=cqlink!70, thin, ->] (11.85,2.72) -- (11.85,3.64);
\node[subtext, anchor=east] at (11.84,3.46) {$b_{\max}$};
\node[subtext] at (12.13,3.27) {$b(t)$};
\node[subtext] at (12.80,2.94) {$\Lambda$};
\node[subtext] at (13.32,2.55) {$T$};
\node[subtext] at (13.62,2.55) {$t$};
\node[eqtext] at (14.76,3.10) {$T\ge\Lambda/b_{\max}$};

\draw[draw=cqlink!35, thin] (11.25,2.30) -- (15.63,2.30);

\node[draw=cqlmark!75,fill=cqldriver,rounded corners=1mm,
      minimum width=0.95cm,minimum height=0.50cm,font=\footnotesize] (a) at (11.97,1.74) {$\ket{a}$};
\node[draw=cqlwarm!85,fill=cqlloss,rounded corners=1mm,
      minimum width=0.95cm,minimum height=0.50cm,font=\footnotesize] (b) at (14.92,1.74) {$\ket{b}$};
\draw[arrow] (a.east) -- (b.west);
\node[subtext] at (13.44,1.95) {$|v|\le g_*/2$};
\node[eqtext] at (13.44,1.13) {$T\ge(2/g_*)\arcsin\sqrt{1-\epsilon}$};
\node[subtext] at (13.44,0.52)
  {Bounded strength and coupling\\ set the physical learning time.};

\path[use as bounding box] (0.10,0.05) rectangle (16.01,8.52);
\end{tikzpicture}%
}

\caption{Overview of coherent quantum learning and the limitations studied in this work.
A register of parameters, prepared in a landscape-independent state vector $\ket{\psi_0}$,
evolves under a landscape-independent driver $H_0(t)$ and a loss potential $b(t)H_L$
and is then measured in the computational basis, with outcome distribution $q_T$.
The cumulative strength of the loss potential is the loss action $\Lambda$.}
\label{fig:overview}
\end{figure}
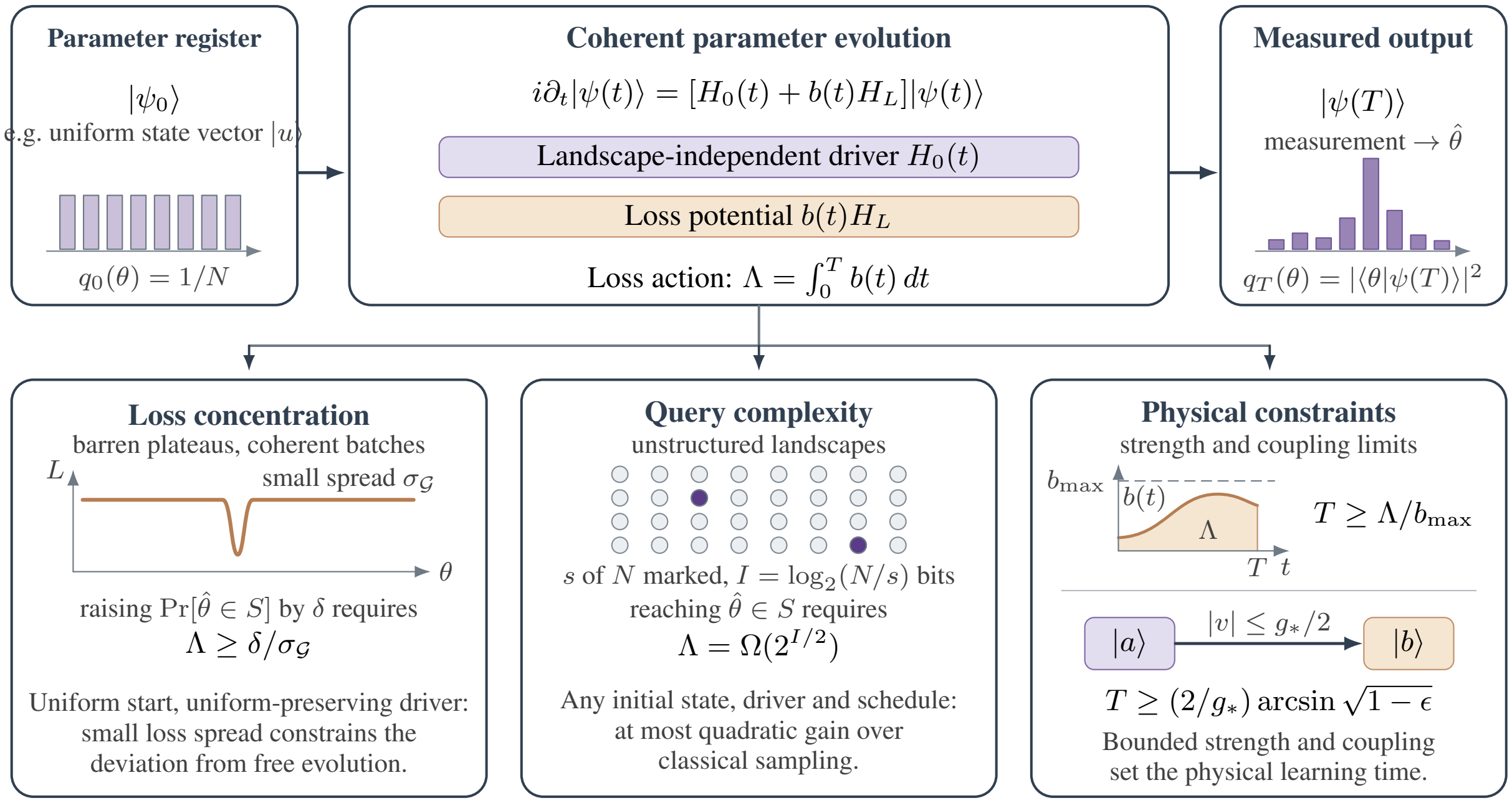

\paragraph*{Resource costs and main results.}

We settle the black-box form of the advantage question. The analysis rests on one resource, the \emph{loss action} $\Lambda$, defined as the time integral of the coefficient of the loss Hamiltonian. It measures the cumulative strength with which the loss landscape influences the evolution of the parameter register. Physical duration is a gauge choice in CQL, since every reparametrization of time leaves the final state unchanged, and $\Lambda$ is the invariant that remains. It also counts the coherent model evaluations of a standard implementation up to logarithmic factors. Loss action thus provides a common measure of computational cost, allowing us to formulate lower bounds on coherent training and, under bounded Hamiltonian strength, relate them to physical evolution time.

One motivation for coherent training is the possibility of avoiding barren plateaus. Hybrid optimization is obstructed when gradients vanish exponentially or when loss values concentrate exponentially, because the optimizer has to resolve these differences from finitely many measurement shots~\cite{larocca2025review}. CQL estimates no gradients, takes no shots during training and updates no classical parameters, so the known arguments do not apply to it. The question that remains is whether concentration of the loss landscape also limits the dynamics of a coherent parameter register. We prove that it does, by proving that a barren plateau-type behaviour is still present in the framework.

Our results, presented together in figure~\ref{fig:overview}, establish several complementary limitations on coherent
learning. First, we show that the distance between the evolving
parameter register and its free evolution is bounded by the loss
action weighted by the loss spread along the free trajectory
(Theorem~\ref{thm:free}). For a uniform initialization and a
Laplacian driver, this yields a barren plateau bound: achieving
a constant improvement over uniform sampling requires loss action
of order at least the inverse standard deviation of the loss
(Corollary~\ref{cor:bp}). We also show that product-type coherent
batch losses can become exponentially concentrated in the number
of hard training examples (Proposition~\ref{prop:batch}). We express the same limitation in statistical terms: for constant progress and at fixed confidence, the required loss action is at least the square root of the minimax number of Bernoulli shots needed to resolve the loss on the scale of its standard deviation (Corollary~\ref{cor:shots}).
Second, we establish query complexity limitations. For
unstructured black-box landscapes, the quantum improvement over
classical sampling is at most quadratic
(Theorem~\ref{thm:quadratic}). More generally, identifying a
low-loss region that represents $I$ bits of information about
an unstructured landscape requires
$\Lambda=\Omega(2^{I/2})$ (Theorem~\ref{thm:info}).
Coherent phase learning is likewise constrained by the
Heisenberg limit (Theorem~\ref{thm:phase}).
Finally, we derive dynamical and physical speed limits.
The loss variance along the actual trajectory bounds the
rate at which the parameter register can depart from its
free evolution (Theorem~\ref{thm:qsl}), while constraints
on Hamiltonian strength and transitions through weakly
coupled subspaces impose additional bounds on physical
learning time.

\paragraph*{Scope and organization.}

All lower bounds are relativized to the coherent model evaluation unitary, under which every landscape on the grid is realized by some circuit. Hybrid and coherent training can be compared on equal terms in this setting. The bounds are worst-case statements about unstructured classes, and they leave larger separations on structured landscape families open. Adiabatic and Hamiltonian descent dynamics achieve exponential query separations on specially constructed landscapes~\cite{gilyen2021subexp,leng2025subexp}, and dynamical simulation yields improved upper bounds for optimization~\cite{catli2026dynamical}. Coherent access to the parameters therefore admits a different complexity regime, in which the evolution exploits structure of the landscape. Our results show that any gain beyond a quadratic factor has to come from such structure, and identifying it within natural learning problems is an important open question.

This manuscript is structured as follows. Section~\ref{sec:setting} introduces the CQL framework, the
oracle access models, and loss action as a measure of
computational cost.
Section~\ref{sec:barren} establishes bounds on coherent learning
in the presence of barren plateaus and examines their
consequences for coherent batch losses.
Section~\ref{sec:query} studies query complexity limitations,
including unstructured optimization, information-theoretic
bounds, and phase learning.
Section~\ref{sec:physical} derives dynamical and physical
constraints on coherent training, relating loss action to
quantum speed limits, physical evolution time, and
two-level learning bottlenecks.
Finally, Section~\ref{sec:discussion} discusses the implications
of these results and directions for coherent learning
on structured landscapes.

\section{Setting}\label{sec:setting}

We now turn this physical picture into a precise computational setting. The central step is to promote the trainable parameters from classical numbers to quantum degrees of freedom and to let the loss landscape act as a potential governing their coherent evolution.
Consider $P$ trainable parameters, each discretized on $m$ bits as in Ref.~\cite{acedo2026cql}. The grid $\Gr=\Gr_m^{P}$ has $N=2^{mP}$ points, and the parameter register has computational basis $\{\ket{\theta}\}_{\theta\in\Gr}$. A \emph{landscape} is a function $L:\Gr\to[0,1]$ with loss Hamiltonian
\begin{equation}
H_L=\sum_{\theta\in\Gr}L(\theta)\,\ket{\theta}\bra{\theta}.
\end{equation}
For a classifier with input $x$ and label $y$, 
Ref.~\cite{acedo2026cql} uses $L(\theta)=1-p_y(x,\theta)$, where $p_y$ is the probability that the model outputs the correct label. We write $\ket{u}=N^{-1/2}\sum_\theta\ket{\theta}$, and $\bar L$ and $\sigma_\Gr$ for the mean and standard deviation of $L$ under the uniform distribution on $\Gr$. For a distribution $q$ on $\Gr$, $\sdev_q(L)$ is the standard deviation of $L$ under $q$, and $[\,\cdot\,]$ denotes the Iverson bracket.

\begin{definition}[CQL protocol]\label{def:cql}
A CQL protocol consists of an initial state $\psi_0$, a driver Hamiltonian $H_0(t)$ and a schedule $b:[0,T]\to[0,\infty)$, all independent of $L$. On landscape $L$ it prepares $\psi(T)$, where
\begin{equation}\label{eq:dyn}
i\partial_t\psi(t)=\bigl[H_0(t)+b(t)H_L\bigr]\psi(t),\qquad \psi(0)=\psi_0,
\end{equation}
and outputs $\hat\theta$ by measuring $\psi(T)$ in the computational basis. Its \emph{loss action} is $\Lambda=\int_0^T b(t)\,dt$. The \emph{free trajectory} $\varphi(t)$ solves Eq.~\eqref{eq:dyn} with $b\equiv 0$.
\end{definition}

The protocol of Ref.~\cite{acedo2026cql} has $H_0(t)=a(t)K$ with $a=e^{\phi}$, $b=e^{\chi}$ and $K=\tfrac12\hat P_\theta^2$ the kinetic operator of a discretized Laplacian. Its clock construction~\cite{cao2025timedependent} reproduces Eq.~\eqref{eq:dyn} in an enlarged space, and batched training concatenates protocols with landscapes $L_1,\dots,L_B$.
 
\begin{definition}[Access models]\label{def:access}
In the quantum model the landscape is available through an evaluation oracle $W_L$, a unitary with
\begin{equation}
W_L\ket{\theta}\ket{0}=\ket{\theta}\bigl(\alpha_0(\theta)\ket{0}+\alpha_1(\theta)\ket{1}\bigr),\qquad |\alpha_0(\theta)|^2=L(\theta),
\end{equation}
together with its inverse and controlled versions. In the sample model, which describes hybrid training, a query at $\theta$ returns a Bernoulli random variable with mean $L(\theta)$. Each use counts as one query.
\end{definition}

For label $y=1$ the unitary $U_{x,\theta}$ of Ref.~\cite{acedo2026cql} equals $W_L(H^{\otimes mP}\otimes I)$, so queries to either unitary are interchangeable. Every landscape is realized by some $W_L$, for instance by a uniformly controlled rotation, so lower bounds in this model apply to the worst model circuit.

\begin{lemma}[Time is a gauge]\label{lem:gauge}
Let $\tau:[0,T']\to[0,T]$ be an increasing $C^1$ bijection. The protocol with driver $\tau'(s)H_0(\tau(s))$ and schedule $\tau'(s)b(\tau(s))$ prepares the same state $\psi(T)$ on every landscape and has the same loss action.
\end{lemma}

\begin{proof}
The function $s\mapsto\psi(\tau(s))$ solves $i\partial_s\psi(\tau(s))=\tau'(s)\bigl[H_0(\tau(s))+b(\tau(s))H_L\bigr]\psi(\tau(s))$ with initial value $\psi_0$, and $\int_0^{T'}\tau'(s)b(\tau(s))\,ds=\Lambda$ by substitution.
\end{proof}

Lemma~\ref{lem:gauge} implies that convergence in physical time can be made arbitrarily fast, as observed for Hamiltonian descent in Ref.~\cite{chakrabarti2026convex}. A meaningful cost must be gauge invariant, and the loss action is. The next remark relates it to the two familiar costs.

\begin{remark}[What the loss action measures]\label{rem:cost}
\emph{Queries.} One query to controlled $W_L$ yields a $(1,mP+5,0)$ block encoding of $H_L$~\cite{acedo2026cql,rattew2023nonlinear}. Assume that the driver is simulable without queries, as for a periodic Laplacian, where $e^{-isK}$ is diagonal after a quantum Fourier transform, and that the schedules are piecewise smooth. Simulation in the interaction picture of the driver with $L^1$-norm scaling~\cite{low2018interaction,berry2020l1,chakrabarti2026convex} then prepares $\psi(T)$ to accuracy $\epsilon$ with $\tilde O(\Lambda)$ queries, where $\tilde O$ hides factors logarithmic in $\Lambda$, $1/\epsilon$ and the derivatives of the schedules. Continuous-time and discrete query algorithms are interconvertible with logarithmic overhead~\cite{cleve2009discrete}. Under these assumptions the loss action counts coherent model evaluations, and a lower bound of $Q$ queries implies $\Lambda=\tilde\Omega(Q)$.

\emph{Physical time.} By Lemma~\ref{lem:gauge}, duration alone carries no cost. It becomes one as soon as the strength of the potential is bounded. If $b(t)\le b_{\max}$ for all $t$, then $T\ge\Lambda/b_{\max}$, with equality when the potential runs at full strength throughout. For $b\equiv1$ the loss action is the evolution time. Every lower bound on $\Lambda$ in this paper is therefore also a lower bound on physical time at bounded potential strength.
\end{remark}

\section{Barren plateaus}\label{sec:barren}

Barren plateau theorems bound the variance of the loss over uniformly random angles~\cite{mcclean2018barren,cerezo2021cost,ragone2024lie,fontana2024adjoint,larocca2025review}. The next lemma transfers them to the CQL grid without approximation.

\begin{lemma}[Grid moments]\label{lem:grid}
Let $L(\theta)=\Tr[O\,U(\theta)\rho\,U(\theta)^\dagger]$, where $\rho$ and $O$ may depend on the data and $\theta_j$ enters $U$ through $r_j$ gates $e^{-i\theta_jG/2}$ with $G^2=I$. If $2^m>2\max_jr_j$, the mean and variance of $L$ over $\Gr$ equal its mean and variance for $\theta$ uniform on $[0,2\pi)^P$.
\end{lemma}

\begin{proof}
As a function of $\theta_j$, $U(\theta)$ is a combination of $e^{i\theta_j\ell/2}$ with $\ell\in\{-r_j,-r_j+2,\dots,r_j\}$. Conjugation therefore makes $L$ a trigonometric polynomial with integer frequencies of modulus at most $r_j$ in $\theta_j$, and $L^2$ has frequencies of modulus at most $2r_j$. For $M=2^m$ points and $0<|k|<M$ one has $M^{-1}\sum_{l=0}^{M-1}e^{2\pi ikl/M}=0$. Every nonconstant Fourier mode of $L$ and $L^2$ thus averages to zero on $\Gr$ and on the torus alike.
\end{proof}

\begin{theorem}[Free-trajectory bound]\label{thm:free}
For every CQL protocol and landscape $L$, let $s_t=\sdev_{p_t}(L)$ with $p_t(\theta)=|\braket{\theta}{\varphi(t)}|^2$. There is a phase $\gamma$ with
\begin{equation}\label{eq:free}
\bigl\|\psi(T)-e^{i\gamma}\varphi(T)\bigr\|\le\int_0^Tb(t)\,s_t\,dt .
\end{equation}
\end{theorem}

\begin{proof}
Let $c(t)=\sum_\theta p_t(\theta)L(\theta)$ and $\tilde\varphi(t)=e^{-i\int_0^tb(r)c(r)dr}\varphi(t)$, which solves Eq.~\eqref{eq:dyn} with $H_L$ replaced by $c(t)I$. With $U(T,t)$ the propagator of Eq.~\eqref{eq:dyn}, Duhamel's formula gives
\begin{equation}
\psi(T)-\tilde\varphi(T)=-i\int_0^TU(T,t)\,b(t)\bigl[H_L-c(t)\bigr]\tilde\varphi(t)\,dt .
\end{equation}
Unitarity and $\|[H_L-c(t)]\varphi(t)\|^2=\sum_\theta p_t(\theta)[L(\theta)-c(t)]^2=s_t^2$ yield Eq.~\eqref{eq:free}.
\end{proof}

The bound uses the loss spread along the free trajectory. A bound in operator norm would be vacuous, because concentrated landscapes contain narrow gorges in which $\|H_L-\bar L\|$ is of order one~\cite{arrasmith2022gorges}.

\begin{corollary}[Barren plateau behaviour]\label{cor:bp}
Let $\psi_0=\ket{u}$ and $H_0(t)\ket{u}\propto\ket{u}$ for all $t$, as holds for every periodic finite-difference or spectral Laplacian. Then for every $S\subseteq\Gr$,
\begin{align}
\Bigl|\Pr[\hat\theta\in S]-\tfrac{|S|}{N}\Bigr|&\le\sigma_\Gr\Lambda,\label{eq:bp1}\\
\bigl|\Exp\,L(\hat\theta)-\bar L\bigr|&\le\sigma_\Gr^2\Lambda(2+\Lambda).\label{eq:bp2}
\end{align}
In particular, $\Pr[\hat\theta\in S]\ge\tfrac12$ with $|S|\le N/4$ requires $\Lambda\ge 1/(4\sigma_\Gr)$. Under the hypotheses of Lemma~\ref{lem:grid}, a barren plateau with $\Var L\le 2^{-cn}$ for an $n$-qubit model forces $\Lambda\ge 2^{cn/2}/4$.
\end{corollary}

\begin{corollary}[Shot-complexity form]\label{cor:shots}
Assume the hypotheses of Corollary~\ref{cor:bp}, let $0<\sigma_\Gr\le1/4$, and suppose that the protocol raises the probability of a set $S$ by at least $\delta>0$ over uniform sampling. Let $M_\eta(\epsilon)$ be the minimax number of independent Bernoulli samples required to distinguish means $1/2-\epsilon$ and $1/2+\epsilon$ with error probability at most $\eta\in(0,1/4)$. Then
\begin{equation}
\Lambda\ge\frac{\delta}{\sigma_\Gr}
=\Omega\!\left(\delta\sqrt{\frac{M_\eta(\sigma_\Gr)}{\log(1/\eta)}}\right).
\label{eq:shot-action}
\end{equation}
In particular, at fixed confidence the coherent loss action is lower bounded by the square root of the shot complexity required to resolve a loss difference on the scale $\sigma_\Gr$.
\end{corollary}

\begin{proof}
Equation~\eqref{eq:bp1} gives $\delta\le\sigma_\Gr\Lambda$. For the binary experiment in the statement, standard Chernoff upper bounds and two-point relative-entropy lower bounds give $M_\eta(\epsilon)=\Theta(\epsilon^{-2}\log(1/\eta))$ for $0<\epsilon\le1/4$. Substituting $\epsilon=\sigma_\Gr$ proves Eq.~\eqref{eq:shot-action}.
\end{proof}

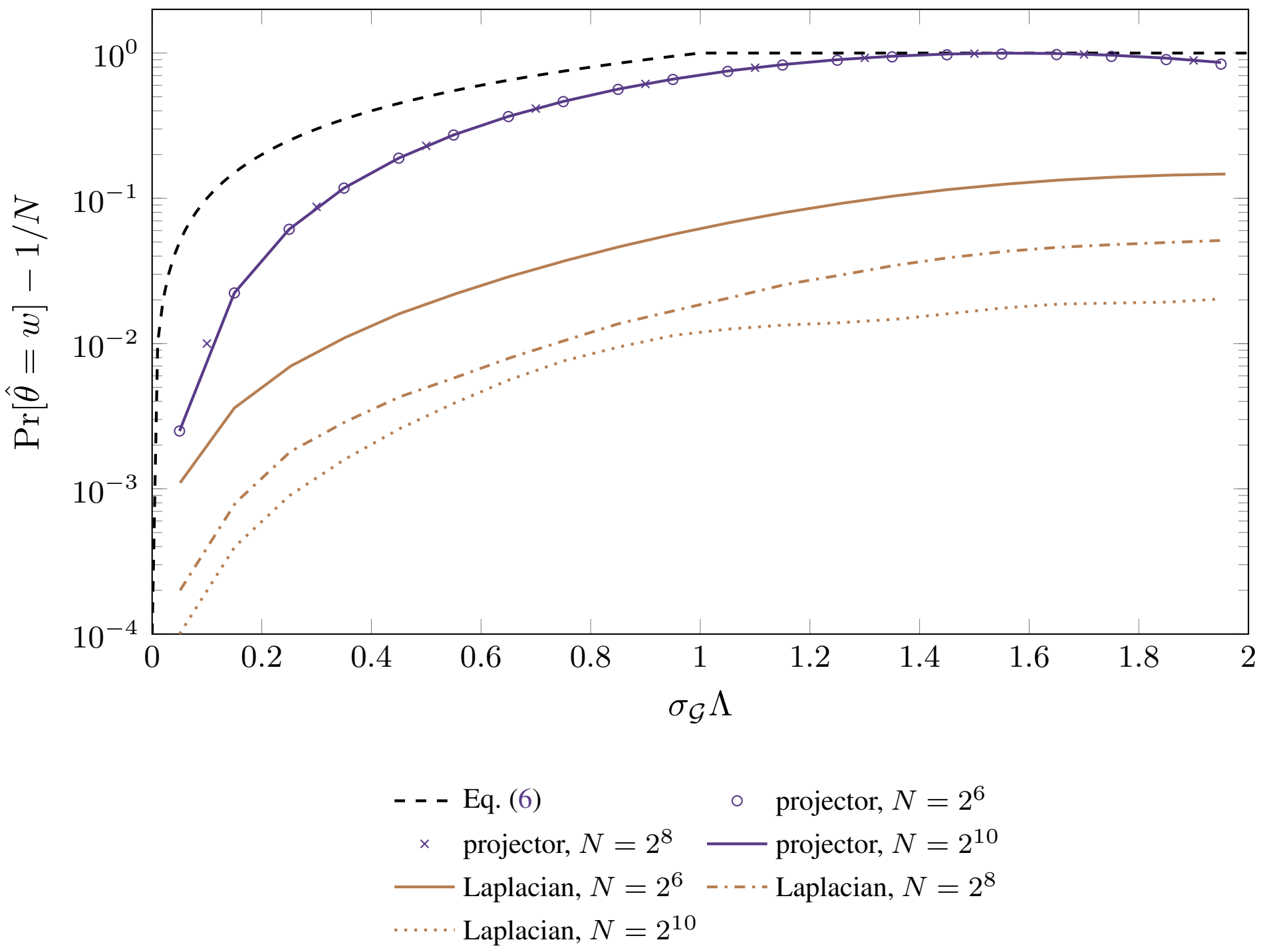
\begin{figure}[t]
\centering
\begin{tikzpicture}
\begin{semilogyaxis}[scale=0.75,
  width=0.98\columnwidth, height=0.60\columnwidth,
  xmin=0, xmax=2, ymin=1e-4, ymax=2,
  xlabel={$\sigma_{\mathcal G}\Lambda$},
  ylabel={$\Pr[\hat\theta=w]-1/N$},
  tick label style={font=\footnotesize},
  label style={font=\small},
  legend columns=2,
  legend style={font=\scriptsize, at={(0.5,-0.22)}, anchor=north, draw=none, cells={anchor=west}},
]
\addplot[black, thick, dashed, domain=0.0001:2, samples=200] {min(x,1)};
\addlegendentry{Eq.~(\ref{eq:bp1})}
\addplot[cqlmark, only marks, mark=o, mark size=1.4pt] coordinates {
(0.050,0.0025) (0.150,0.0223) (0.250,0.0612) (0.350,0.1175) (0.450,0.1890) (0.550,0.2728) (0.650,0.3654) (0.750,0.4632) (0.850,0.5622) (0.950,0.6583) (1.050,0.7477) (1.150,0.8267) (1.250,0.8922) (1.350,0.9415) (1.450,0.9727) (1.550,0.9843) (1.650,0.9760) (1.750,0.9481) (1.850,0.9018) (1.950,0.8389)};
\addlegendentry{projector, $N=2^{6}$}
\addplot[cqlmark, only marks, mark=x, mark size=1.6pt] coordinates {
(0.100,0.0100) (0.300,0.0873) (0.500,0.2298) (0.700,0.4147) (0.900,0.6129) (1.100,0.7929) (1.300,0.9261) (1.500,0.9915) (1.700,0.9787) (1.900,0.8897)};
\addlegendentry{projector, $N=2^{8}$}
\addplot[cqlmark, thick] coordinates {
(0.050,0.0025) (0.150,0.0223) (0.250,0.0612) (0.350,0.1176) (0.450,0.1892) (0.550,0.2732) (0.650,0.3662) (0.750,0.4645) (0.850,0.5643) (0.950,0.6614) (1.050,0.7521) (1.150,0.8327) (1.250,0.9001) (1.350,0.9514) (1.450,0.9847) (1.550,0.9986) (1.650,0.9926) (1.750,0.9670) (1.850,0.9227) (1.950,0.8615)};
\addlegendentry{projector, $N=2^{10}$}
\addplot[cqlwarm, thick] coordinates {
(0.051,0.0011) (0.150,0.0036) (0.253,0.0070) (0.352,0.0110) (0.450,0.0160) (0.555,0.0221) (0.650,0.0288) (0.757,0.0375) (0.852,0.0464) (0.955,0.0570) (1.050,0.0676) (1.151,0.0796) (1.260,0.0926) (1.353,0.1037) (1.452,0.1149) (1.557,0.1252) (1.654,0.1335) (1.755,0.1399) (1.861,0.1446) (1.958,0.1469)};
\addlegendentry{Laplacian, $N=2^{6}$}
\addplot[cqlwarm, thick, dashdotted] coordinates {
(0.051,0.0002) (0.152,0.0008) (0.252,0.0018) (0.353,0.0029) (0.452,0.0043) (0.551,0.0058) (0.654,0.0080) (0.753,0.0105) (0.851,0.0137) (0.957,0.0170) (1.057,0.0208) (1.157,0.0256) (1.256,0.0296) (1.352,0.0344) (1.453,0.0390) (1.559,0.0432) (1.650,0.0459) (1.757,0.0481) (1.856,0.0497) (1.960,0.0514)};
\addlegendentry{Laplacian, $N=2^{8}$}
\addplot[cqlwarm, thick, dotted] coordinates {
(0.050,0.0001) (0.151,0.0004) (0.251,0.0009) (0.352,0.0016) (0.452,0.0026) (0.552,0.0039) (0.650,0.0056) (0.751,0.0076) (0.853,0.0095) (0.952,0.0114) (1.054,0.0126) (1.151,0.0134) (1.253,0.0139) (1.356,0.0147) (1.456,0.0161) (1.553,0.0176) (1.655,0.0187) (1.753,0.0190) (1.855,0.0193) (1.952,0.0203)};
\addlegendentry{Laplacian, $N=2^{10}$}
\end{semilogyaxis}
\end{tikzpicture}
\caption{
Excess success probability on the needle landscape $L=1-\delta_{\theta,w}$ against the rescaled loss action $\sigma_{\mathcal G}\Lambda$ for a single parameter on $N$ grid points. Blue: projector driver $H_0=-\ket{u}\bra{u}$ with $b\equiv1$, whose curves for all $N$ coincide and reach the target near $\sigma_{\mathcal G}\Lambda=\pi/2$. Red: Laplacian driver $H_0(t)=a(t)K$, where $K=\tfrac12\hat P_\theta^2$ is the spectral kinetic operator with integer momenta on the periodic grid, with Hamiltonian descent schedules $a(t)=\kappa_0(1+t)^{-3}$ and $b(t)=(1+t)^{3}$ and the strength $\kappa_0$ optimized (Appendix~\ref{app:num}). Dashed: the bound of Eq.~\eqref{eq:bp1}.}

\label{fig:bp}
\end{figure}

The proof of Corollary~\ref{cor:bp} is in Appendix~\ref{app:cor}. The bound is tight up to a constant. For the needle landscape $L=1-\delta_{\theta,w}$ one has $\sigma_\Gr=\sqrt{N-1}/N$, and the driver $H_0=-\ket{u}\bra{u}$ with $b\equiv1$ reaches $w$ with probability close to one at $\Lambda=\pi\sqrt N/2$~\cite{farhi1998analog}, which is $\sigma_\Gr\Lambda\approx\pi/2$. Figure~\ref{fig:bp} shows the resulting collapse in $\sigma_\Gr\Lambda$ across grid sizes. The Laplacian driver of Ref.~\cite{acedo2026cql} stays far below the bound on a single parameter, in line with the absence of a search speedup for quantum walks on low-dimensional lattices~\cite{childs2004spatial}.

A hybrid optimizer facing the same landscape must resolve loss differences of order $\sigma_\Gr$ from samples, which costs $\Omega(\bar L(1-\bar L)/\sigma_\Gr^2)$ samples per comparison at fixed confidence~\cite{arrasmith2021gradientfree}. Corollary~\ref{cor:bp} places the coherent cost at no less than the square root of this per-comparison cost. Corollary~\ref{cor:shots} isolates this statistical primitive without committing to a particular gradient estimator. It concerns quantum-measurement shots rather than the number of independent training examples; the end-to-end sample cost of an optimizer can be larger because it may have to resolve many coordinates and repeat the estimation over many iterations. The point is that replacing this loop by coherent dynamics does not improve the black-box precision dependence beyond its quadratic quantum limit. Warm starts enter Theorem~\ref{thm:free} through $s_t$. A wavepacket centered at a prior guess escapes the plateau only if its free evolution visits a region of non-negligible loss variance, which is the regime in which classical surrogates of the landscape also become available~\cite{cerezo2025simulability}. For the clock construction of Ref.~\cite{acedo2026cql} with uniform start, the free trajectory is $\xi(t)\otimes\ket{u}$ with $\xi(t)$ the free clock state, and the same argument yields Eq.~\eqref{eq:bp1} with $\Lambda$ replaced by $\int_0^T\|e^{\chi(\hat X_t)}\xi(t)\|\,dt$, which tends to $\Lambda$ for a sharply localized clock.

\begin{proposition}[Coherent batches]\label{prop:batch}
Let $L_B(\theta)=1-\prod_{b=1}^{B}p_{y_b}(x_b,\theta)$ be the joint loss of a coherently evaluated batch~\cite{acedo2026cql}. If for every $\theta\in\Gr$ at least $k$ samples of the batch satisfy $p_{y_b}(x_b,\theta)\le1-\kappa$, then $\sigma_\Gr(L_B)\le(1-\kappa)^k$. A uniformly started protocol with a periodic Laplacian then requires $\Lambda\ge\delta(1-\kappa)^{-k}$ to raise the probability of any set by $\delta$.
\end{proposition}

\begin{proof}
The variable $X=1-L_B$ takes values in $[0,(1-\kappa)^k]$, so $\Var L_B=\Var X\le\Exp X^2\le(1-\kappa)^{2k}$. Corollary~\ref{cor:bp} gives the rest.
\end{proof}

Label noise, present in the numerical example of Ref.~\cite{acedo2026cql}, makes $k$ grow linearly with $B$, so the product-type batch loss produces a barren plateau in the batch size. The empirical mean loss is free of this effect. Its Hamiltonian $B^{-1}\sum_bH_{L_b}$ has a block encoding with normalization one built from one query per sample by a linear combination of unitaries, and its grid variance approaches that of the population loss as $B$ grows. For sequential batches with uniform start, Theorem~\ref{thm:free} applied to each segment gives $\|\psi_B-e^{i\gamma}\ket{u}\|\le\sum_b\sigma_b\Lambda_b$, where $\sigma_b$ and $\Lambda_b$ belong to batch $b$. Sequential training thus inherits the plateau batch by batch.

\section{Query complexity}\label{sec:query}

We now move from the dynamical obstruction caused by loss concentration to the more general question of how much coherent access can reduce the number of model evaluations.
Theorem~\ref{thm:quadratic} is a worst case statement. It compares the two access models of Definition~\ref{def:access} on classes of landscapes that have no structure beyond the black box, and it says that the costs of hybrid and coherent training on the hardest members of such a class differ by at most a square root. Part~(i) takes the worst case over the needle family $\Fam_1$. Part~(ii) is finer, since it fixes the gap profile $\{\Delta_\theta\}$ and takes the worst case only over which grid point carries which loss value. Neither part bounds the advantage on a single landscape or on a restricted family. An algorithm designed for a family with exploitable structure, such as periodicity or a hidden low-dimensional dependence, is free to beat the square root there, and the exponential separations discussed after the proof are of this kind.

\subsection{Unstructured optimization}

\begin{theorem}[Quadratic ceiling]\label{thm:quadratic}
(i) Let $\Fam_1=\{1-\delta_{\theta,w}:w\in\Gr\}$. Every CQL protocol that outputs $\hat\theta=w$ with probability at least $p$ on every landscape in $\Fam_1$ has
\begin{equation}
\Lambda\ge\frac p8\sqrt N-\frac1{2\sqrt N}.
\end{equation}
Every quantum algorithm needs $\Omega(\sqrt N)$ queries to $W_L$ on $\Fam_1$, and every algorithm in the sample model needs $\Omega(N)$ queries.

(ii) Let $L$ have a unique minimizer $\theta^\ast$ with gaps $\Delta_\theta=L(\theta)-L(\theta^\ast)>0$, and let $H_\Delta=\sum_{\theta\ne\theta^\ast}\Delta_\theta^{-2}$. Identifying $\theta^\ast$ with constant confidence takes $\tilde\Theta(\sqrt{H_\Delta})$ queries to $W_L$ and $\tilde\Theta(H_\Delta)$ queries in the sample model.

In both cases the quantum query count is at least the square root of the sample count, up to logarithmic factors.
\end{theorem}

\begin{proof}
The bound on $\Lambda$ in (i) is the case $s=1$ of Theorem~\ref{thm:info} below. On $\Fam_1$ one may take $W_L\ket{\theta}\ket{c}=\ket{\theta}\ket{c\oplus[\theta=w]}$, the oracle of unstructured optimization, for which $\Omega(\sqrt N)$ queries are necessary~\cite{bennett1997strengths} and $O(\sqrt N)$ suffice~\cite{grover1996fast}. In the sample model a query at $\theta\ne w$ returns $1$ with certainty, so $\Omega(N)$ queries are needed. Part (ii) is best-arm identification with rewards $1-L(\theta)$. The oracle $W_L$ is the coherent bandit oracle of Ref.~\cite{wang2021bandits}, which establishes $\tilde\Theta(\sqrt{H_\Delta})$ queries, and the sample bounds are those of Refs.~\cite{mannor2004sample,evendar2006action}.
\end{proof}

The ceiling extends to precision. Estimating $L(\theta)$ to additive error $\epsilon$ takes $\Theta(1/\epsilon)$ queries to $W_L$~\cite{brassard2002amplitude,nayak1999median} and $\Theta(1/\epsilon^2)$ samples. Lifting the ceiling requires a restricted landscape class. Exponential query separations exist for adiabatic evolution and Hamiltonian descent on specially constructed landscapes~\cite{gilyen2021subexp,leng2025subexp}, and the Hamiltonian descent separation of Ref.~\cite{leng2025subexp} uses an additional potential with its own schedule, outside the two-term form of Ref.~\cite{acedo2026cql}. On convex landscapes there is no quantum speedup over gradient descent for nonsmooth objectives in high dimension~\cite{garg2021nospeedup}, and zeroth-order Hamiltonian descent matches classical query bounds under a no-fast-forwarding assumption~\cite{chakrabarti2026convex}. Coherent training on classical data also leaves the sample complexity of learning unchanged up to constant factors~\cite{arunachalam2018optimal}.

Whether CQL reaches the ceiling depends on the driver. The projector driver reaches it (Fig.~\ref{fig:bp}). The Laplacian driver acts as a quantum walk on the $P$-dimensional torus, and time-independent walks achieve $O(\sqrt N)$ spatial search only in more than four dimensions, with logarithmic overhead in four~\cite{childs2004spatial}. Adiabatic schedules attain the optimal scaling only with knowledge of the position of the avoided crossing~\cite{braida2025unstructured}.

\subsection{Information-theoretic limits}

The preceding bounds focus on identifying a single optimal point. More generally, one may ask how the required loss action grows as learning confines the output to an increasingly small  low-loss region of parameter space.

\begin{theorem}[Information speed limit]\label{thm:info}
Let $1\le s\le N$ and $\Fam_s=\{1-\one_S:S\subseteq\Gr,\ |S|=s\}$. If a CQL protocol outputs $\hat\theta\in S$ with probability at least $p$ on every landscape $1-\one_S\in\Fam_s$, then
\begin{equation}\label{eq:info}
\Lambda\ge\frac p8\sqrt{\frac Ns}-\frac12\sqrt{\frac sN}=\frac p8\,2^{I/2}-\frac12\,2^{-I/2},
\end{equation}
where $I=\log_2(N/s)$ is the drop in entropy from the uniform distribution on $\Gr$ to the uniform distribution on $S$. The driver $H_0=-\ket{u}\bra{u}$ with $b\equiv1$ outputs $\hat\theta\in S$ with certainty at $\Lambda=\frac\pi2\sqrt{N/s}$.
\end{theorem}

The proof is in Appendix~\ref{app:info}. The achievability statement holds because the dynamics stays in the span of $\ket u$ and the uniform state on $S$, whose overlap is $\sqrt{s/N}$~\cite{farhi1998analog}. Learning $I$ bits about an unstructured landscape therefore costs a loss action of order $2^{I/2}$, and no driver or schedule improves this scaling.

\begin{remark}[The cost of a learned state]
Theorem~\ref{thm:info} measures progress by information about the landscape. Quantities attached to the output state alone place no constraint on learning. An $L$-independent driver lowers the Shannon entropy of $\hat\theta$ to zero at zero loss action by steering $\ket u$ to a fixed grid point, and the learned state vector $\ket{\theta^\ast}$ has circuit complexity at most $mP$, so bounds on the growth of circuit complexity~\cite{haferkamp2022linear} are met trivially. The relevant quantity is the query complexity of converting $\ket u$ into the family $\{\ket{\theta^\ast(L)}\}$ over the landscape class, which the generalized adversary bound determines up to constant factors~\cite{lee2011state}. Theorem~\ref{thm:info} evaluates it as $\Theta(2^{I/2})$ for unstructured classes.
\end{remark}

\subsection{Phase learning and the Heisenberg limit}

In the interferometric example of Ref.~\cite{acedo2026cql}, a photon traverses a Mach--Zehnder interferometer with an unknown phase $\vartheta$ in one arm and the control phase $\theta$ in the other, and the loss is $L_\vartheta(\theta)=\sin^2[(\theta-\vartheta)/2]$.

\begin{theorem}[Heisenberg ceiling]\label{thm:phase}
(i) For every CQL protocol on the landscapes $L_\vartheta$, the quantum Fisher information of $\psi(T)$ with respect to $\vartheta$ satisfies $F_Q\le\Lambda^2$. Every locally unbiased estimator built from $\nu$ independent repetitions has standard deviation at least $1/(\sqrt\nu\,\Lambda)$.

(ii) A hybrid pipeline that records $Q$ single-photon detections at adaptively chosen controls has classical Fisher information at most $Q$, hence standard deviation at least $1/\sqrt Q$.

(iii) Every protocol that uses the unknown phase shifter coherently $Q$ times has $F_Q\le Q^2$.
\end{theorem}

Part (iii) is the Heisenberg limit~\cite{giovannetti2006metrology}, attained by phase estimation and by adaptive multipass protocols with classical feedback~\cite{higgins2007heisenberg}. By part (i), resolving $\vartheta$ to the grid spacing $2\pi/2^m$ with $\nu=O(1)$ repetitions requires $\Lambda=\Omega(2^m)$. The coherent gain over single-pass hybrid learning is therefore at most quadratic, and it originates in the repeated coherent use of the phase shifter, a resource that classical feedback protocols already exploit. The proofs are in Appendix~\ref{app:phase}.

\section{Dynamical and physical constraints}\label{sec:physical}

The preceding results establish limitations on coherent learning
in terms of oracle access and loss concentration. We now examine
the dynamical and physical constraints on the evolution of the
parameter register. We first bound its departure from the free
evolution in terms of loss action. We then consider physical
evolution time, showing how constraints on Hamiltonian strength
and coupling can impose additional limitations on coherent training.

\subsection{A loss-action speed limit}

Theorem~\ref{thm:free} compares the register with its free evolution along the free trajectory. The next bound uses the actual trajectory.

\begin{theorem}[Loss-action speed limit]\label{thm:qsl}
For every CQL protocol and landscape $L$, with $q_t(\theta)=|\braket{\theta}{\psi(t)}|^2$,
\begin{equation}\label{eq:qsl}
\arccos\bigl|\braket{\varphi(T)}{\psi(T)}\bigr|\le\int_0^Tb(t)\,\sdev_{q_t}(L)\,dt\le\frac{\Lambda}{2}.
\end{equation}
\end{theorem}

Equation~\eqref{eq:qsl} is essentially a Mandelstam--Tamm bound~\cite{mandelstam1945,anandan1990geometry,deffner2017speed} in the interaction picture of the driver (Appendix~\ref{app:qsl}). Its integrand is the loss spread of the current state, so the maximal rate at which the register departs from its free evolution decreases as the register concentrates on a level set of $L$. When the driver leaves the uniform start stationary, reaching $|\braket{\theta^\ast}{\psi(T)}|^2\ge1-\eta$ requires $\Lambda\ge2\arccos(N^{-1/2}+\sqrt\eta)$, which approaches $\pi$, because $|\braket{u}{\psi(T)}|\le N^{-1/2}+\sqrt\eta$. A driver tailored to a single known landscape can prepare $\ket{\theta^\ast}$ directly at zero loss action. Speed limits with growing cost therefore concern families of landscapes.

\subsection{Physical limits to CQL}
\label{subsec:physical-limits-cql}

The loss action quantifies the computational cost of coherent learning, but by itself does not constrain its physical duration, since time can be reparameterized. Physical time becomes a meaningful resource once the available Hamiltonian strength is bounded. We now translate our action bounds into runtime bounds and ask how quickly a trivial initial state can evolve into a learned state under such physical constraints.
Lloyd's analysis of the
physical limits of computation makes this energy--time tradeoff explicit
\cite{Lloyd2000Ultimate}.

The Mandelstam--Tamm quantum speed limit and its extensions constrain how
quickly a state can change \cite{Giovannetti2003Limits,Giovannetti2003Speed}.
Given the Planck's constant $\hbar$, let $i\hbar\partial_t|\psi(t)\rangle=
H_{\mathrm{phys}}(t)|\psi(t)\rangle$ and define
\begin{equation}
 \Delta E(t)=\sqrt{\langle H_{\mathrm{phys}}(t)^2\rangle_{\psi(t)}
                    -\langle H_{\mathrm{phys}}(t)\rangle_{\psi(t)}^2}.
\end{equation}
The geometric form of the bound is
\begin{equation}
 \int_0^T\Delta E(t)\,dt\geq
 \hbar\arccos|\langle\psi(0)|\psi(T)\rangle|.
 \label{eq:cql-physical-qsl}
\end{equation}
For a time-independent Hamiltonian and orthogonal initial and final states,
this gives $T\geq\pi\hbar/(2\Delta E)$. The complementary
Margolus--Levitin bound gives
\begin{equation}
 T_{\perp}\geq\max\left\{
 \frac{\pi\hbar}{2\Delta E},
 \frac{\pi\hbar}{2(\langle H_{\mathrm{phys}}\rangle-E_0)}\right\},
 \label{eq:cql-orthogonal-qsl}
\end{equation}
where $E_0$ is the ground-state energy \cite{Margolus1998Maximum}.
Here $\Delta E$ is the state's energy uncertainty, \emph{not} in general the
spectral gap $g=E_1-E_0$. Moreover, the factor $\pi/2$ applies to
orthogonalization; a nonorthogonal learned state requires the angle in
Eq.~\eqref{eq:cql-physical-qsl}.

For CQL, write the physical generator as
$H_{\mathrm{phys}}(t)=H_{\mathrm{drv}}(t)+B(t)H_L$, where $H_L$ is the
dimensionless loss Hamiltonian and $B(t)$ has units of energy. The earlier
loss action, expressed in physical units, is
$\Lambda=\hbar^{-1}\int_0^T B(t)\,dt$. Consequently, a hardware constraint
$0\leq B(t)\leq B_{\max}$ converts any lower bound on loss action into
\begin{equation}
 T\geq\frac{\hbar\Lambda}{B_{\max}}.
 \label{eq:cql-action-time}
\end{equation}
In particular, under the hypotheses of the barren plateau corollary,
$T\geq\hbar/(4B_{\max}\sigma_G)$. Thus exponentially small loss spread
already implies exponentially long physical learning time at polynomially
bounded energy, without an assumption about a spectral gap.
It is interesting to note that an inverse-gap obstruction can also be established when the gap controls the coupling through which learning must proceed. The following statement makes
that additional physical assumption explicit.

\subsection{Two-level learning bottlenecks}

\medskip
\noindent\textbf{Proposition (Two-level learning bottleneck).}
\emph{Suppose the evolution from a trivial state vector $|a\rangle$ to an orthogonal
learned state vector $|b\rangle$ is confined to the fixed subspace
$\operatorname{span}\{|a\rangle,|b\rangle\}$. Suppose every allowed control
has, on this subspace, the physical Hamiltonian}
\begin{equation}
 H_{\mathrm{eff}}(t)=c(t)I+
 \begin{pmatrix}
  \delta(t)/2 & v(t)\\
  v(t)^* & -\delta(t)/2
 \end{pmatrix},
 \qquad |v(t)|\leq g_*/2,
 \label{eq:cql-bottleneck-model}
\end{equation}
\emph{where $g_*>0$ is an energy scale. Starting in $|a\rangle$, attaining
$|\langle b|\psi(T)\rangle|^2\geq1-\epsilon$, with $0\leq\epsilon<1$,
requires}
\begin{equation}
 T\geq\frac{2\hbar}{g_*}\arcsin\sqrt{1-\epsilon}.
 \label{eq:cql-gap-time}
\end{equation}

\noindent\textit{Proof.}
Let $p(t)=|\langle b|\psi(t)\rangle|^2$. The Schr\"odinger equation and
normalization imply
\begin{equation}
 |\dot p(t)|\leq\frac{2|v(t)|}{\hbar}\sqrt{p(t)[1-p(t)]}.
\end{equation}
Hence $|d(\arcsin\sqrt{p})/dt|\leq|v(t)|/\hbar$ wherever $0<p<1$;
the integrated inequality extends to the endpoints by continuity.
Since $p(0)=0$, integration gives
$\arcsin\sqrt{p(T)}\leq g_*T/(2\hbar)$, proving the claim.
The argument permits arbitrary time-dependent detuning $\delta(t)$ and does
not assume adiabatic evolution. $\square$

For a fixed coupling $v$ and a detuning that crosses zero, the instantaneous
gap of Eq.~\eqref{eq:cql-bottleneck-model} is
$\sqrt{\delta(t)^2+4|v|^2}$, so its minimum is $g_*=2|v|$.
Thus Eq.~\eqref{eq:cql-gap-time} is an inverse-minimum-gap lower bound for
this avoided-crossing model. Exact transfer requires $T\geq\pi\hbar/g_*$;
resonant evolution with $\delta=0$ saturates it. In that case the initial
energy uncertainty is $g_*/2$, consistently with
Eq.~\eqref{eq:cql-orthogonal-qsl}.

\medskip
\noindent\textbf{Corollary (Exponential physical learning time).}
\emph{For a family satisfying the proposition, if
$g_*(n)\leq E_{\mathrm{ref}}\,\operatorname{poly}(n)e^{-\alpha n}$ for
$\alpha>0$ and a fixed energy unit $E_{\mathrm{ref}}$, then any fixed-error
transfer obeys}
\begin{equation}
 T(n)=\Omega\!\left(
 \frac{\hbar}{E_{\mathrm{ref}}}
 \frac{e^{\alpha n}}{\operatorname{poly}(n)}\right).
\end{equation}

This provides a precise mechanism by which a hard learning instance can
remain physically slow despite fully coherent training: the useful amplitude
must pass through an exponentially weak coupling. Its applicability must be
established for the chosen problem Hamiltonian and allowed controls.
A small gap of the final loss Hamiltonian alone does not imply this bound;
nor does computational hardness by itself prove an exponentially small gap.
For adiabatic CQL, the relevant gap is that of the full driver-plus-loss
Hamiltonian along the preparation path. Rigorous adiabatic theorems quantify
gap-dependent sufficient runtimes \cite{Jansen2007Bounds}, but those
sufficient conditions are not universal runtime lower bounds. Additional
controls or transitions through other levels can invalidate the two-level
hypothesis. Subject to the stated coupling and energy constraints, however,
Eq.~\eqref{eq:cql-gap-time} proves that an exponentially small learning
bottleneck entails exponentially long physical preparation time.

\section{Discussion and outlook}\label{sec:discussion}

Computation is a physical process, and learning is no exception~\cite{Lloyd2000Ultimate}. Acquiring information about an unknown objective requires computational resources, while the dynamics implementing the learning process are subject to physical constraints. Quantum coherence offers different means of accessing and processing information within these constraints. Coherent quantum learning provides a computational setting in which these constraints can be examined together.

The coherent dynamics of CQL obeys the same query complexity constraints as any quantum algorithm that learns from a black-box model, and the loss action is its gauge-invariant cost. Barren plateaus force this cost to scale with the inverse standard deviation of the loss, black-box landscapes cap the advantage at a quadratic factor, and the information extracted about an unstructured landscape sets an exponential speed limit. These results leave room for advantages on structured landscapes and suggest four directions. The first is attainability. A projector driver reaches the quadratic ceiling, and the Laplacian driver behaves as a lattice walk, for which fast spatial search requires more than four dimensions~\cite{childs2004spatial}. Whether Hamiltonian descent schedules close this gap for few parameters is open. The second is structure. Exponential separations for adiabatic and Hamiltonian descent dynamics~\cite{gilyen2021subexp,leng2025subexp} rely on landscapes with special geometry, and model classes of practical interest with such geometry would give CQL a provable role. The third is encoding. Mean-loss batch Hamiltonians avoid the exponential flattening of Proposition~\ref{prop:batch}, and potentials built from amplitudes such as $\sqrt{L}$ may recover the quadratic precision gain of amplitude estimation near zero loss. A fourth direction is dynamical design. Double-bracket, imaginary-time, frictional, and Hamiltonian-descent flows provide distinct mechanisms for concentrating amplitude or removing energy~\cite{gluza2026doublebracket,catli2026dynamical}. Establishing which flow geometries exploit structure in realistic learning landscapes, while retaining an efficient coherent implementation of the data-dependent potential, would connect CQL to this broader algorithmic programme.

\subsection{Open problems}
Our results provide answers about the cost of coherent quantum learning on unstructured landscapes. The
questions below remain open, first for coherent learning and then for quantum
machine learning more broadly.
\begin{enumerate}
\item \emph{Do the limits hold for realistic models?} Our results refer to the worst-case complexity. Whether the same limits apply to the losses of circuits used in
practice is open.
\item \emph{Where can a larger advantage come from?} Any gain beyond quadratic must
exploit structure in the landscape. Identifying such structure in learning problems
of practical interest is the central question for coherent learning.
\item \emph{Do warm starts help?} Starting close to a good solution avoids the
barren plateau bound. Whether such starts preserve a quantum advantage or make the
problem easy for classical methods as well is open.
\item \emph{Is there an end-to-end advantage on classical data?} Many proposed
speedups assume fast quantum access to classical data. The cost of loading the
data, or classical algorithms inspired by the quantum ones, can remove the
advantage~\cite{aaronson2015read,tang2019quantum}. A learning task of practical
relevance with a provable end-to-end quantum advantage on classical data remains
to be found~\cite{schuld2022quantum}.
\end{enumerate}
It is the hope that the present work stimulates some of these lines of research.

\section{Acknowledgments}
L.P.\ and A.W.\ have been supported by A*STAR under its Young Investigator Research Grant (YIRG) M25N8c0131. This work has also been supported by the National Research Foundation, Singapore through the National Quantum Office, hosted in A*STAR, under its Centre for Quantum Technologies Funding Initiative (S24Q2d0009). J.E.\ acknowledges funding from the German Federal Ministry of Research, Technology and Space (BMFTR) through the projects Hybrid++, QuSol, and MUNIQC-Atoms, from the Deutsche Forschungsgemeinschaft (DFG) under Germany's Excellence Strategy through MATH+ (EXC-2046/1, project ID 390685689), and from the European Research Council through the ERC Advanced Grant DebuQC (grant agreement No.~101098279).

\emph{AI Declaration.}
During the preparation of this work the authors used Claude (Anthropic) and ChatGPT (OpenAI) to
proofread the manuscript.
Results and proofs of the physical lower bound as well as the idea for the quadratic speedup were developed and verified by the
authors. 
Claude was used to prove Corollary 1 about barren plateaus, as well as proofs of the Heisenberg ceiling and information speed limit. The authors reviewed and edited all generated material and take full
responsibility for the content of the manuscript.
\appendix

\section{Proof of the barren plateau behaviour}\label{app:cor}

\begin{customcor}{\ref*{cor:bp}}[Barren plateau behaviour]
Let $\psi_0=\ket{u}$ and $H_0(t)\ket{u}\propto\ket{u}$ for all $t$, as holds for every periodic finite-difference or spectral Laplacian. Then for every $S\subseteq\Gr$,
\begin{align}
\Bigl|\Pr[\hat\theta\in S]-\tfrac{|S|}{N}\Bigr|&\le\sigma_\Gr\Lambda,\\
\bigl|\Exp\,L(\hat\theta)-\bar L\bigr|&\le\sigma_\Gr^2\Lambda(2+\Lambda).
\end{align}
In particular, $\Pr[\hat\theta\in S]\ge\tfrac12$ with $|S|\le N/4$ requires $\Lambda\ge 1/(4\sigma_\Gr)$. Under the hypotheses of Lemma~\ref{lem:grid}, a barren plateau with $\Var L\le 2^{-cn}$ for an $n$-qubit model forces $\Lambda\ge 2^{cn/2}/4$.
\end{customcor}

\begin{proof}

Under the hypotheses, $\varphi(t)=e^{i\lambda(t)}\ket{u}$ for a real function $\lambda$, and $s_t=\sigma_\Gr$. Theorem~\ref{thm:free} gives $\epsilon:=\|\psi(T)-e^{i\gamma}\ket{u}\|\le\sigma_\Gr\Lambda$ for some phase $\gamma$. For unit vectors,
\begin{equation}
1-|\braket{u}{\psi}|^2\le2\bigl(1-|\braket{u}{\psi}|\bigr)\le\|\psi-e^{i\gamma}u\|^2,
\end{equation}
so the trace distance between $\ket\psi\bra\psi$ and $\ket u\bra u$ is at most $\epsilon$. Since $0\le\Pi_S\le I$ for the projector $\Pi_S$ onto $\mathrm{span}\{\ket\theta:\theta\in S\}$, Eq.~\eqref{eq:bp1} follows. For Eq.~\eqref{eq:bp2} write $e^{-i\gamma}\psi(T)=\ket u+\ket\delta$ with $\|\delta\|=\epsilon$. Using $\bra u(H_L-\bar L)\ket u=0$, $\|(H_L-\bar L)\ket u\|=\sigma_\Gr$ and $\|H_L-\bar L\|\le1$,
\begin{align}
\bigl|\Exp L(\hat\theta)-\bar L\bigr|&=\bigl|2\,\mathrm{Re}\bra\delta(H_L-\bar L)\ket u+\bra\delta(H_L-\bar L)\ket\delta\bigr|\nonumber\\
&\le2\epsilon\sigma_\Gr+\epsilon^2\le\sigma_\Gr^2\Lambda(2+\Lambda).
\end{align}
If $|S|\le N/4$ and $\Pr[\hat\theta\in S]\ge\tfrac12$, Eq.~\eqref{eq:bp1} gives $\sigma_\Gr\Lambda\ge\tfrac14$. Under the hypotheses of Lemma~\ref{lem:grid}, $\sigma_\Gr^2=\Var L\le2^{-cn}$, which gives the final statement.
\end{proof}

\section{Proof of the information speed limit }\label{app:info}
\begin{customthm}{\ref{thm:info}}[Information speed limit]
Let $1\le s\le N$ and $\Fam_s=\{1-\one_S:S\subseteq\Gr,\ |S|=s\}$. If a CQL protocol outputs $\hat\theta\in S$ with probability at least $p$ on every landscape $1-\one_S\in\Fam_s$, then
\begin{equation}
\Lambda\ge\frac p8\sqrt{\frac Ns}-\frac12\sqrt{\frac sN}=\frac p8\,2^{I/2}-\frac12\,2^{-I/2},
\end{equation}
where $I=\log_2(N/s)$ is the drop in entropy from the uniform distribution on $\Gr$ to the uniform distribution on $S$. The driver $H_0=-\ket{u}\bra{u}$ with $b\equiv1$ outputs $\hat\theta\in S$ with certainty at $\Lambda=\frac\pi2\sqrt{N/s}$.
\end{customthm}
\begin{proof}
    
Fix $S$ with $|S|=s$ and let $\psi_S$ be the state of the protocol on landscape $1-\one_S$. The term $b(t)I$ only contributes the global phase $e^{-i\int_0^tb}$, so we may compare $\psi'_S=e^{i\int_0^tb}\psi_S$, which evolves under $H_0(t)-b(t)\Pi_S$, with the free trajectory $\varphi$. Since $\partial_t\braket{\psi'_S}{\varphi}=-ib(t)\braket{\Pi_S\psi'_S}{\Pi_S\varphi}$,
\begin{equation}
\partial_t\|\psi'_S-\varphi\|^2=-2\,\mathrm{Re}\,\partial_t\braket{\psi'_S}{\varphi}\le2b(t)\|\Pi_S\varphi(t)\|.
\end{equation}
Average over $S$ uniformly among the $s$-subsets of $\Gr$. Because $\Exp_S\Pi_S=(s/N)I$, Jensen's inequality gives $\Exp_S\|\Pi_S\varphi(t)\|\le\sqrt{s/N}$, and integration yields
\begin{equation}\label{eq:upper}
\Exp_S\|\psi'_S(T)-\varphi(T)\|^2\le2\Lambda\sqrt{s/N}.
\end{equation}
For the lower bound, $\|\psi'_S-\varphi\|\ge\|\Pi_S\psi'_S\|-\|\Pi_S\varphi\|\ge\sqrt p-\|\Pi_S\varphi(T)\|$. By Markov's inequality, $\|\Pi_S\varphi(T)\|^2>p/4$ holds for a fraction at most $4s/(pN)$ of the subsets, and every other subset satisfies $\|\psi'_S(T)-\varphi(T)\|^2\ge p/4$. Hence
\begin{equation}
\Exp_S\|\psi'_S(T)-\varphi(T)\|^2\ge\Bigl(1-\frac{4s}{pN}\Bigr)\frac p4=\frac p4-\frac sN .
\end{equation}
Combining with Eq.~\eqref{eq:upper} gives Eq.~\eqref{eq:info}. For achievability, let $\ket{\bar s}$ be the uniform state on $S$. Then $\Pi_S\ket u=\sqrt{s/N}\,\ket{\bar s}$, so the evolution under $-\ket u\bra u-\Pi_S$ from $\ket u$ stays in $\mathrm{span}\{\ket u,\ket{\bar s}\}$, where it is the two-level problem of Ref.~\cite{farhi1998analog} with overlap $g=\sqrt{s/N}$. The population of $\ket{\bar s}$ equals $\sin^2(gt)+g^2\cos^2(gt)$, which is one at $t=\pi/(2g)$.
\end{proof}
\section{Proof of the Heisenberg ceiling }\label{app:phase}
\begin{customthm}{\ref{thm:phase}}[Heisenberg ceiling]
(i) For every CQL protocol on the landscapes $L_\vartheta$, the quantum Fisher information of $\psi(T)$ with respect to $\vartheta$ satisfies $F_Q\le\Lambda^2$. Every locally unbiased estimator built from $\nu$ independent repetitions has standard deviation at least $1/(\sqrt\nu\,\Lambda)$.

(ii) A hybrid pipeline that records $Q$ single-photon detections at adaptively chosen controls has classical Fisher information at most $Q$, hence standard deviation at least $1/\sqrt Q$.

(iii) Every protocol that uses the unknown phase shifter coherently $Q$ times has $F_Q\le Q^2$.

\end{customthm}

\begin{proof}
    
For a Hermitian operator $A$ let $\spr A=\lambda_{\max}(A)-\lambda_{\min}(A)$.

\begin{lemma}\label{lem:qfi}
Let $\psi_\vartheta(t)$ solve $i\partial_t\psi_\vartheta=H_\vartheta(t)\psi_\vartheta$ with $\vartheta$-independent initial state, where $H_\vartheta(t)$ depends smoothly on $\vartheta$. Then
\begin{equation}
F_Q\bigl(\psi_\vartheta(T)\bigr)\le\Bigl(\int_0^T\spr\,\partial_\vartheta H_\vartheta(t)\,dt\Bigr)^2 .
\end{equation}
\end{lemma}

\begin{proof}
Let $U(t,r)$ be the propagator. Differentiating the time-ordered exponential gives
\begin{align}
\partial_\vartheta U(T,0)&=-iU(T,0)\,h,\\
h&=\int_0^TU(t,0)^\dagger\,\partial_\vartheta H_\vartheta(t)\,U(t,0)\,dt,
\end{align}
with $h$ Hermitian. For the pure state vector $\psi_\vartheta(T)=U(T,0)\psi_0$ this gives $F_Q=4\Var_{\psi_0}(h)\le(\spr h)^2$. Unitary conjugation preserves the spectrum, and $\lambda_{\max}$ and $\lambda_{\min}$ are respectively subadditive and superadditive, so $\spr h\le\int_0^T\spr\,\partial_\vartheta H_\vartheta(t)\,dt$. A bound of the same form appears in Ref.~\cite{pang2017adaptive}.
\end{proof}

\emph{Part (i).} The driver does not depend on $\vartheta$, so $\partial_\vartheta H(t)=-\tfrac12b(t)\sum_\theta\sin(\theta-\vartheta)\ket\theta\bra\theta$, whose spread is at most $b(t)$. Lemma~\ref{lem:qfi} gives $F_Q\le\Lambda^2$. The Fisher information of $\nu$ independent repetitions is at most $\nu\Lambda^2$, and the quantum Cram\'er--Rao bound~\cite{braunstein1994statistical} gives the claim.

\emph{Part (ii).} At control $\theta_j$ the photon exits one port with probability $p_j=\cos^2[(\vartheta-\theta_j)/2]$. The Fisher information of this outcome is $(\partial_\vartheta p_j)^2/[p_j(1-p_j)]=1$ whenever $0<p_j<1$, and zero otherwise. When controls are chosen adaptively from earlier outcomes, the Fisher information of the full record is the sum of the conditional expectations of the per-detection Fisher informations, which is at most $Q$. The classical Cram\'er--Rao bound gives the claim.

\emph{Part (iii).} Model each use of the phase shifter as evolution for unit time under $\vartheta\ket{1}\bra{1}$ on the arm qubit, interleaved with $\vartheta$-independent unitaries on arbitrary ancillas. The total integral of $\spr\,\partial_\vartheta H_\vartheta$ equals $Q$, and Lemma~\ref{lem:qfi} gives $F_Q\le Q^2$.
\end{proof}

\section{Proof of the Loss-action speed limit }\label{app:qsl}
\begin{customthm}{\ref{thm:qsl}}[Loss-action speed limit]
For every CQL protocol and landscape $L$, with $q_t(\theta)=|\braket{\theta}{\psi(t)}|^2$,
\begin{equation}
\arccos\bigl|\braket{\varphi(T)}{\psi(T)}\bigr|\le\int_0^Tb(t)\,\sdev_{q_t}(L)\,dt\le\frac{\Lambda}{2}.
\end{equation}
\end{customthm}
\begin{proof}
    
Let $U_0(t)$ be the propagator of the driver and $\psi_I(t)=U_0(t)^\dagger\psi(t)$. Then $i\partial_t\psi_I=b(t)\,U_0(t)^\dagger H_LU_0(t)\,\psi_I$, and the energy uncertainty of this generator in $\psi_I(t)$ equals $b(t)\,\sdev_{q_t}(L)$ because $H_L$ is diagonal and $U_0(t)\psi_I(t)=\psi(t)$. The Fubini--Study distance $\arccos|\braket{\psi_I(0)}{\psi_I(T)}|$ is at most the length of the curve $\psi_I$, which is the time integral of the energy uncertainty~\cite{anandan1990geometry,deffner2017speed}. Finally $\braket{\psi_I(0)}{\psi_I(T)}=\braket{U_0(T)\psi_0}{\psi(T)}=\braket{\varphi(T)}{\psi(T)}$, and $\sdev_q(L)\le\tfrac12$ for every distribution $q$ because $L$ takes values in $[0,1]$.

\end{proof}
\section{Numerical details}\label{app:num}

Figure~\ref{fig:bp} uses a single parameter on $N=2^m$ points with $m\in\{6,8,10\}$ and the needle at $w=N/2$. The projector curves use $H_0=-\ket u\bra u$ and $b\equiv1$, computed by exact diagonalization. The Laplacian curves use the spectral discretization $K=\tfrac12\hat P_\theta^2$ with integer momenta, the Hamiltonian descent schedules $a(t)=\kappa_0(1+t)^{-3}$ and $b(t)=(1+t)^{3}$, uniform initial state, and second-order split-step integration with step $5\times10^{-3}$. The strength $\kappa_0$ is chosen from $\{0.003,0.01,0.03,0.1,0.3,1,3,10\}$ to maximize the success probability for $\sigma_\Gr\Lambda\le2$, with optima $3$, $1$ and $0.1$ for $m=6,8,10$.

\bibliography{ref.bib}

\end{document}